# Interfraction Error Identification In Transit Portal Dosimetry Time Series Using Spatio-Temporal Deep Learning

Tim H A Stassen[1,2], Viacheslav Iarkin[2,3], Frank Verhaegen[2,3] and Cecile J A Wolfs[2,3]

[1] Medical Image Analysis Group, Department of Biomedical Engineering, Eindhoven University of Technology, The Netherlands

[2] Maastro, Maastricht Radiation Oncology Institute, Maastricht, The Netherlands

[3] Department of Radiation Oncology, GROW Research Institute for Oncology and Reproduction, Maastricht University Medical Centre+, Maastricht, The Netherlands

E-mail: cecile.wolfs@maastrichtuniversity.nl

## Abstract

**Objective** Major innovations in radiotherapy (RT) result in higher dose delivery complexity, increasing the importance of delivered dose verification. The electronic portal imaging device (EPID) can measure exit radiation during treatment by creating 2D portal dose image (PDIs). During treatment, anatomical or positional changes of the patient may cause spatial dose delivery errors. Deep learning (DL) models already showed potential in spatial error identification using PDI-based dose difference images. However, the temporal recurrence of such errors over subsequent fractions can be systematic or random by nature and should be included in clinical decision-making to maintain acceptable dose levels. The aim of this study is to develop an AI model that can simultaneously classify spatial and temporal errors in dose difference image time series (ITS). **Approach** Realistic anatomical and positioning errors were simulated within the planning CT images of 43 lung cancer patients over 10 fractions. Simulated 2D PDIs containing these errors were compared with the original PDIs, using γ-analysis and relative dose difference, generating a dataset of dose difference ITS. DL architectures capable of handling spatio-temporal data were developed and trained to identify the spatial error type (e.g. tumor shift or patient rotation) and temporal error nature (systematic or random recurrence) present in the ITS. Additionally, the optimal number of fractions used for temporal classification was investigated. **Main results** On the test set, the best performing model showed a good spatial accuracy of 0.80. Temporal accuracy showed very good performance of 0.93. Temporal performance improved most when increasing the number of fractions in the ITS up to five (accuracy 0.93), after which it increased less substantially, reaching an accuracy of 0.94 using eight fractions. **Significance** This study presents the capability of DL models to simultaneously classify spatial and temporal errors, aiding automated identification and monitoring of clinically occurring errors in EPID dosimetry-based treatment verification.

## 1. Introduction

Dose-guided radiotherapy (DGRT) is a verification technique for radiotherapy, to monitor if the delivered radiation dose corresponds to the planned dose during the actual radiotherapy (RT) treatment. The delivered dose can be measured using an electronic portal imaging device (EPID). EPID images can be used to reconstruct the delivered dose in the form of 2D portal dose images (PDIs), 3D dose distributions, or 4D time-dependent distributions. These EPID-measured dose distributions can then be compared to the planned dose distribution which can be calculated based on the patient’s anatomy (i.e. a CT image) and the treatment plan (Van Elmpt et al., 2005).

Differences between calculated and (EPID-)measured dose distributions can be quantified and visualized using relative or absolute dose difference maps (DD-maps) and/or using γ-maps. γ-Maps, based on the γ-analysis, are point-by-point comparisons between delivered and planned doses including dose difference (DD) and distance-to-agreement (DTA) criteria. The DTA is introduced to correct for the over-sensitivity of conventional DD calculations in steep-gradient dose regions (Low et al., 1998; Low and Dempsey, 2003). γ-Analysis can be performed by 2D, 3D or even 4D comparisons (Podesta et al., 2014), but are in current clinical practice often reduced to 1D metrics. These 1D metrics (e.g. γ-pass/fail rate, mean γ-value, and near maximum γ-value) have also been used by several studies to identify treatment errors (Bojechko and Ford, 2015; Vieillevigne et al., 2015; Wolfs et al., 2017). However, spatial information is lost by reducing multidimensional information to a few values. Conversely, manual evaluation of γ-maps of multiple patients (including dozens of fractions) leads to a drastic increase in workload in clinical practice and is therefore not feasible.

Dose delivery deviations can occur in each treatment fraction due to patient-related changes such as anatomical changes or positioning errors. These differences may express differently over time, which is referred to in this study as the error nature. Error nature can be categorized into two types: systematic dose differences and random dose differences (Persoon et al., 2012). Systematic dose differences commonly occur over several fractions as the treatment progresses and are caused by potentially incremental issues such as tumor regression and/or considerable weight loss. Random dose differences are often induced by daily varying uncertainties present during dose delivery, e.g. patient positioning and/or organ filling. For systematically occurring errors, treatment replanning may be warranted to maintain acceptable dose levels. Random dose differences are more difficult to compensate for but in cases with strongly varying random dose differences, it may be necessary to increase radiation field margins. Both systematic and random errors can be detected using γ-analysis results from EPID measurements performed during treatment (Persoon et al., 2012). However, to determine whether a dose deviation is systematic or random, analysis of dose difference ITS is necessary. In other words, adding an inter-fractional temporal dimension to the already complex and time consuming evaluation of γ-maps.

In the past decade, artificial intelligence (AI) has been widely used in the medical field to analyze data, including in RT (Huang et al., 2021). In recent years, deep learning (DL) was introduced to RT to perform image data analyses for treatment verification, showing promising results in different types of classifications (Osman and Maalej, 2021; Potter et al., 2020; Tomori et al., 2018; Wang et al., 2020). The DL performance was also compared with domain expert techniques (Interian et al., 2018) and showed the potential of convolutional neural networks (CNNs) for error detection and identification during treatment. Wolfs et al. (2020) showed test set accuracies of 96.1% (main error type), 86.8% (error subtype), and 72.9% (error magnitude) by using such 2D γ-maps.

To account for multiple fractions in classification, the domain of the AI input changes from single 2D images to a (stacked) 2D image time series (ITS). Such data series are often used in different fields as satellite acquisitions and remote sensing (Verbesselt et al., 2010). By using ITS, data consists of a spatial and a temporal dimension. Due to both this spatial and temporal property of an ITS, deep learning architectures other than CNN, which focus only on spatial data, should be considered. Different kinds of deep learning architectures have been proposed to handle ITS spatio-temporal information. Most implemented architectures mainly consist of a combination of CNNs and recurrent neural networks (RNNs) (Carrasco-Davis et al., 2019; Chelali et al., 2021; Moskolaï et al., 2021; Pelletier et al., 2019). In the medical field, spatio-temporal deep learning has been used to perform cardiac segmentation, cardiovascular disease assessment, and cardiac motion tracking (Hernandez et al., 2021). With such an AI model, a more comprehensive situation of a patient’s treatment can be determined without drastically increasing the workload on physicians and medical physicists.

This study aims to apply the concept of AI-based spatio-temporal classification to treatment verification PDIs. As such, the aim is to develop an automated AI-based classification approach that is able to simultaneously identify the spatial error type as done by Wolfs et al. (2020) and the temporal error nature as investigated by Persoon et al. (2012) (which was done with threshold-based methods), using multiple inter-fraction 2D dose difference maps. This work is a novel approach since this combines the challenges of the creation of an ITS data set (containing different error types and the nature of the error occurring over time) and the development and testing of an AI-based error classification model for present RT treatment errors.

## 2. Methods and Materials

### 2.1 Data

Anonymized CT images and radiotherapy plans of 43 lung cancer patients (47 volumetric modulated arc therapy (VMAT) treatment plans) were used for data simulation. Data was modified to introduce errors relative to the original CT images. The original and modified CT images were used to predict 2D time-integrated (2D-TI) transit dose images with and without included errors: $PDI_0$ and $PDI_n$, respectively. The PDIs were calculated using in-house developed software (Van Elmpt et al., 2005).

### 2.2 Error simulation

Artificial errors within the original CT images were introduced. These artificial errors aimed to simulate different clinically relevant and realistic errors over time. In this work, errors were divided into two groups: anatomical and positioning errors. To simulate anatomical changes, certain anatomical structures within the planning CT image were modified. Anatomical errors included tumor shift, tumor regression, pleural effusion, and mediastinum shift. Anatomical structure shifts were performed by rigid translation. Tumor shift was simulated by shifting the gross tumor volume (GTV) in the cranial-caudal direction and the segmented mediastinum volume was shifted in the left-right direction. Tumor regression was simulated by shrinking the GTV toward its center of mass, using non-rigid deformation. To simulate pleural effusion, a volume of fluid (Hounsfield unit value: 0) was introduced in the lung containing the GTV. Due to the gravitational pooling effect, fluid was simulated posterior to the GTV, assuming the patient lies in a supine position during treatment. For positioning errors the position of the patient relative to the machine was altered, by rigidly translating or rotating the complete CT image.

Simulation of multiple treatment fractions containing errors was performed to reconstruct the presence of errors (spatial) and their behavior over time (temporal). Figure 1 shows an example of how errors could be present and could develop over several fractions. Here, random errors and two different types of systematic errors are visualized. Random errors occur without a preferred direction or place in time (as indicated by the green diamonds in Figure 1). In purely random errors, the average error over all fractions is expected to be (near) zero. In the simulations, data points were therefore sampled randomly without a major average deviation of the error over all fractions. Systematic offset simulations considered the first fraction magnitude as an offset (the orange dots in Figure 1). This error maintained its magnitude for all simulated fractions. In systematic trend simulations, errors gradually increased or decreased per fraction, dependent on the starting magnitude (as shown by the black crosses in Figure 1). Error magnitudes were initialized per treatment plan. For the first fraction, random and systematic error magnitudes were randomly chosen within the error ranges of Table 1. In later fractions, error magnitudes were determined based on the previous fraction. Changes in consecutive error magnitudes were drawn from a normal distribution with a small, error type-specific standard deviation range, shown in Table 1. Normal distribution sampling was included to obtain a more realistic variation of error occurrence between different fractions compared with a fixed step size. The small standard deviation was used to maintain the error magnitude within the error range and to not increase or decrease too fast per fraction. Not all included spatial error types can occur systematically and randomly by nature. For example, tumor volume usually only decreases along the course of treatment. Tumor regression is therefore considered only systematic in this study. An overview of simulated errors, magnitudes, and applicable directions is shown in Table 1.

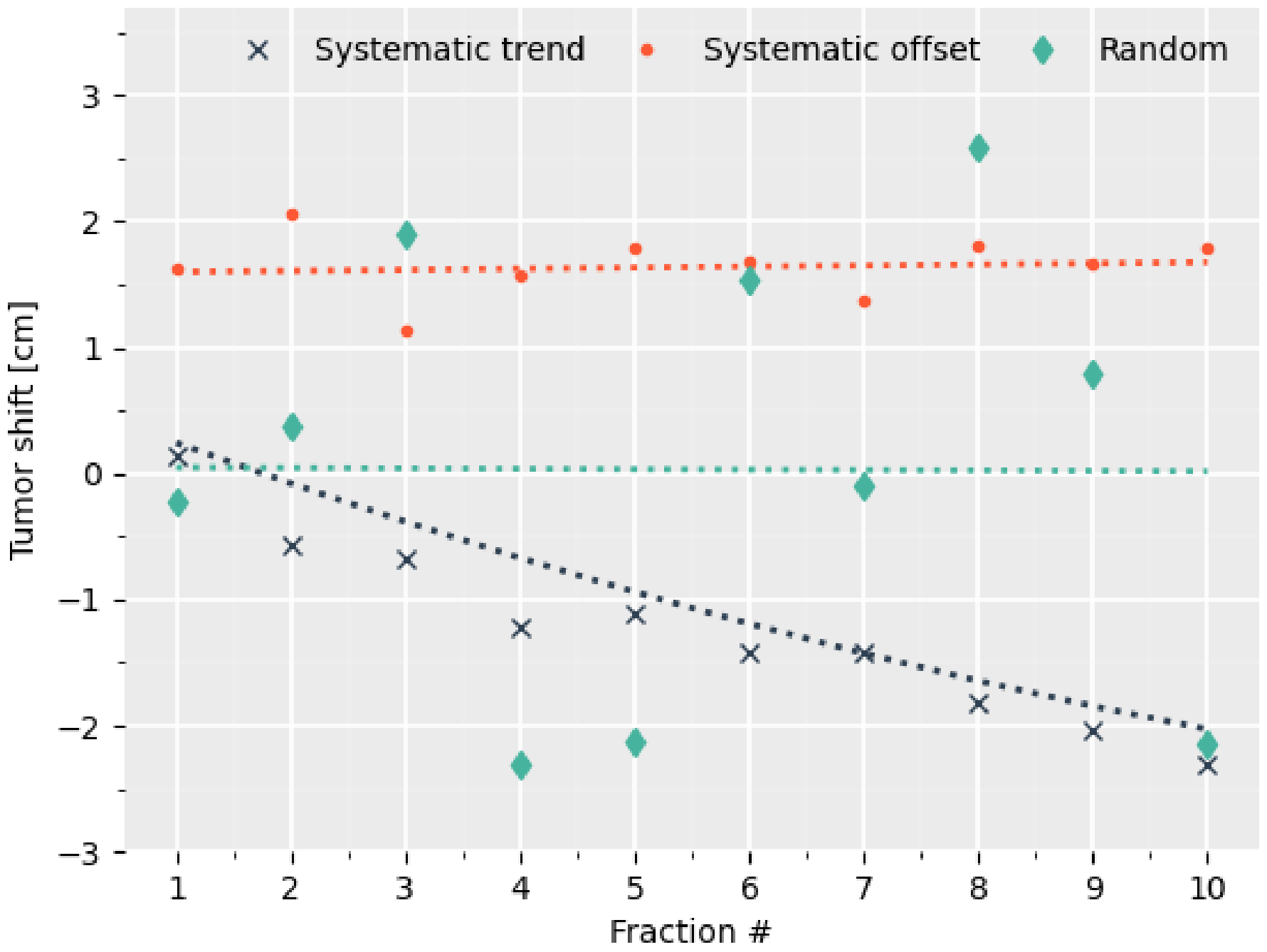

**Figure 1:** An example of how tumor shifts of different error natures were simulated over 10 fractions. Random errors, represented by the green diamonds, show irregular differences between consecutive fractions, without necessarily preferring one direction as the fraction number increases. Systematic trend errors, indicated by the black crosses, show a gradually increasing tumor shift (trend) from the baseline position. Systematic offset errors, as indicated by the orange dots, show a nearly fixed positional deviation over all fractions, as if the tumor at an offset compared to the baseline position.

**Table 1:** An overview of different error types simulated based on every unique treatment plan and corresponding CT image. Every simulation is performed for a sequence of 10 fractions. In the case of systematic errors, two different kinds of systematic errors were simulated. The Error Range corresponds to the maximum and minimum value of the tumor property during the error type simulation. SD Range is the standard deviation value range which is used to sample the actual error value from. The number of simulations per radiotherapy treatment plan (RTP) depends on the applicable error nature of the error type.

| Error Type | Error Nature | Error Range | SD Range | Direction | #Simulations (per RTP) |
| --- | --- | --- | --- | --- | --- |
| **Anatomical** | | | | | |
| Tumor Shift | Systematic/Random | 0.1 - 2.4 cm | 0.01 - 0.4 | cranial-caudal | 3 · 10 |
| Tumor regression | Systematic | 99 - 0 % | 0.1 - 20 | PTV center of mass | 1 · 10 |
| Pleural Effusion | Systematic/Random | 0.5 - 5 cm | 0.02 - 0.4 | - | 3 · 10 |
| Mediastinum Shift | Systematic/Random | 0.2 - 1.6 cm | 0.05 - 0.18 | left-right | 3 · 10 |
| **Positioning** | | | | | |
| Translation | Systematic/Random | 0.3 - 2.1 cm | 0.01 - 0.6 | along x,y or z | 3 · 10 |
| Rotation | Systematic/Random | 0.2 - 1 ° | 0.1 - 0.4 | around x,y or z axis | 3 · 10 |
| **Total:** | | | | | **160** |

Depending on the tumor type and stage, in clinical practice, patients receive around 30 fractions per treatment wherein approximately 10 to 15 EPID measurements will be acquired. Therefore, for each treatment plan, 10 fractions with introduced errors were simulated. An overview of a 10-fraction simulation of a single error type is shown in Figure 2. The simulation of every error in different natures for each unique treatment plan resulted in 160 simulations, generating a total data set of 7520 fractions or 15040 VMAT arcs.

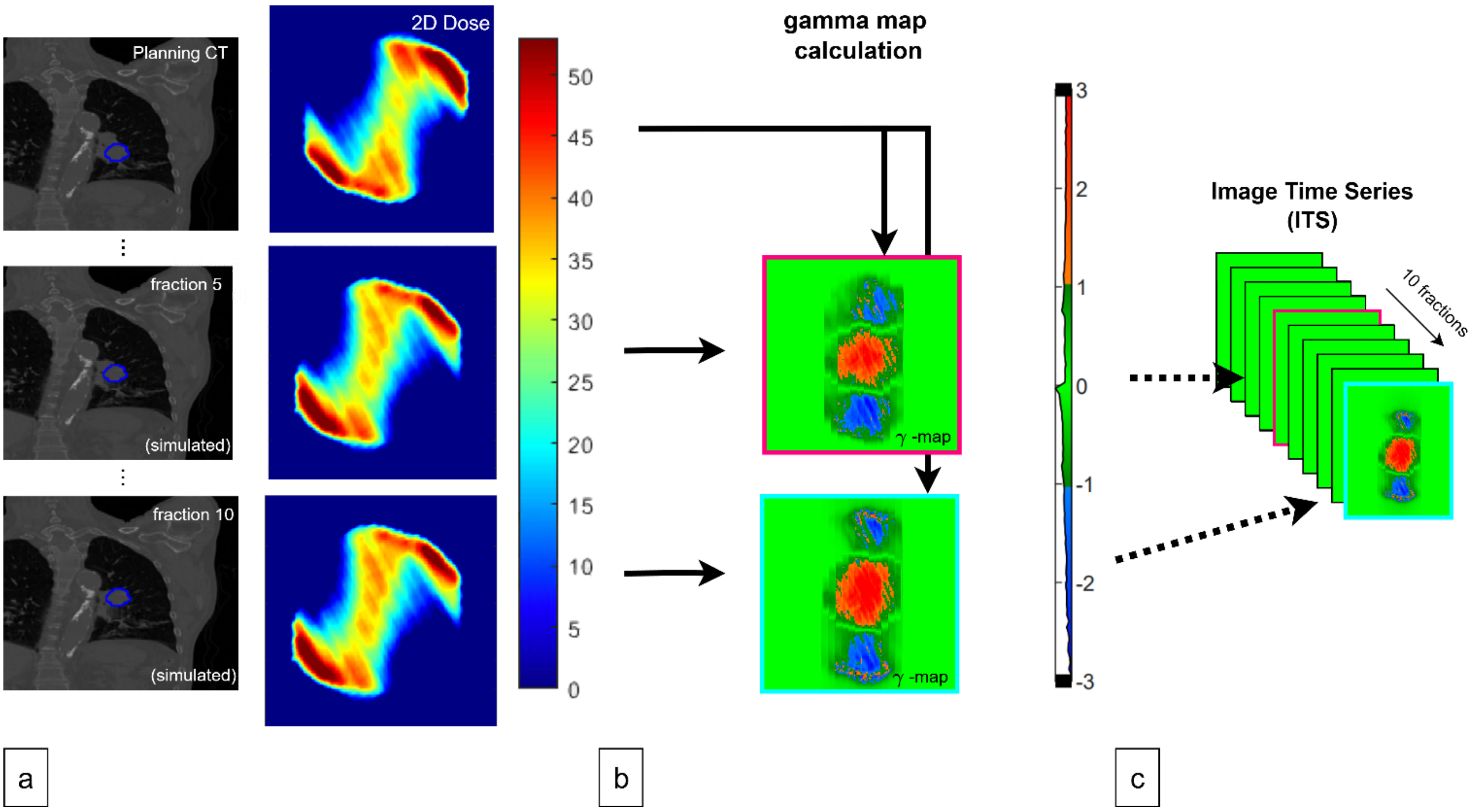

**Figure 2:** A schematic example of the simulation workflow to acquire the Image Time Series (ITS) is visualized. An example of a tumor shift simulation is performed on the CT-scan in the cranial direction. The effect of the error simulation on the 2D dose is calculated in (b) with the use of γ-maps based on the original dose image. This simulation is repeated 10 times in a systematic or random order to obtain the corresponding ITS shown in (c).

## 2.3 Data processing

$PDI_n$, including the simulated errors, were compared with the original $PDI_0$ of each unique treatment plan. The comparison was performed using γ-analysis, with the clinically standard DD and DTA criteria of [3%, 3mm] (Low and Dempsey, 2003). Despite being the clinical standard, [3%, 3mm] γ-maps might obscure spatial information that can be beneficial for AI models. Wolfs & Verhaegen (2022) compared the performance of CNNs using several γ-maps with more strict DD and DTA criteria, as well as other dose comparison maps resulting from simpler dose comparison methods as input. This study showed that stricter DD and/or DTA criteria but especially more direct dose comparison methods such as relative DD maps improved error classification performance of CNNs. Therefore, in the present study, relative DD maps (rDD) were also included to potentially improve classification performance.

Data was divided into a training, validation, and test set, in a patient-based procedure to ensure all data of a patient was assigned to the same set, preventing patient-specific selection bias. In total, 35 plans (11200 γ- and rDD maps), six plans (1920 γ- and rDD maps), and another six plans (1920 γ- and rDD maps) were assigned to the train, validation, and test set, respectively. Additional data processing steps were implemented before the data was used as input for the AI models. These preprocessing steps are further specified in Supplementary Material A.

## 2.4 Model Architectures

In literature, different architectural principles for AI have been developed to serve different specific applications. CNNs are, for instance, well known for their excellent results in image processing. Recurrent neural networks (RNNs) were designed with feedback loops that enable the memorization of previous inputs, and are therefore used to handle sequential data. A large number of RNN architecture modules have been developed over time, including the (unidirectional) Long Short-Term Memory (LSTM) unit and the Gated Recurrent Unit (GRU). LSTMs and GRUs are optimized to handle important sequential information changes regardless of whether the information is several or thousands of steps away from the other relevant information. These units solved the challenges conventional RNN architectures had with the large amount of intermediate steps between the two relevant parts of information (Rehmer and Kroll, 2020). GRUs were developed in 2014 by (Cho, 2014) as a simplified version of the LSTM, meaning an individual GRU contains a lower number of trainable parameters than a LSTM unit. RNN architectures using GRUs show similar performance to RNNs using LSTM units (Cheng et al., 2023; Chung et al., 2014) and therefore may be preferred over LSTM units.

Hybrid architectures, combining CNN and RNN modules, have been proposed in several studies where sequential image (e.g. spatio-temporal) data is used, predominantly in satellite image time series (SITS) (Cheng et al., 2023; Moskolaï et al., 2021). The reasoning to combine CNNs and RNNs in spatio-temporal deep learning is because of the structure of the input data. In spatio-temporal data, multiple images (spatial information) are ordered based on the time point of the acquisition (temporal information). Therefore, to extract the spatial information within the images a CNN is recommended. RNNs are used to memorize the sequential information of these multiple images. A previously developed hybrid spatio-temporal architectures is the convolutional RNN (convRNN) (Shi et al., 2015). ConvRNN architectures refer in the present study to either a convolutional LSTM (convLSTM) or a convolutional GRU (convGRU) unit. These units simply exchange the matrix multiplications inside the LSTM or GRU unit by a convolutional operation (Shi et al., 2015). Using this technique, the spatial information in the ITS images is maintained, as well as the sequential data of the ITS. ConvRNN architectures showed their potential in spatio-temporal deep learning, especially in remote sensing or satellite imagery, tracking for instance landscape and/or seasonal changes (Moskolaï et al., 2021).

Three different architectures (four different configurations) were developed in the present study to perform spatial and temporal classifications on 2D $\gamma$- and rDD-maps. The architectures included were: a bidirectional convolutional RNN (BiconvRNN), a ResNet-convolutional RNN (ResNet-convRNN), and a Time Series Vision Transformer (TSViT).

Bidirectional RNNs are an enhanced variant of the original designed and earlier described unidirectional RNN. In the unidirectional RNN, the data is fed into the neural network in one single direction or fixed sequence. The feedback loops in this architecture enable the memorization of this input sequence. In a bidirectional RNN, two RNNs are used (often the exact same architecture), where in one of the RNNs the input is sent in the original temporal order and in the other the data is sent in reversed temporal order. This has been shown to improve classification and forecasting performance over unidirectional RNN architectures (Hanson et al., 2018; Schuster and Paliwal, 1997). In the present study, the bidirectional RNN principle is applied to a convRNN with either LSTM or GRUs backbone module, creating a biconvRNN.

The developed ResNet-convRNN architecture was based on the architectures used in Courtney and Sreenivas, 2020 and Gessert et al., 2019. In present study these architectures were constructed by adding a ResNet9 architecture (without classification head) as an encoder module prior to the convRNN module, again with either LSTM or GRUs. Two different configurations of the ResNet layers were applied before training. One was random initialization of the layer weights, which is done by default before training (i.e. training from scratch). The other configuration was the initialization of pretrained ResNet layer weights. Pretrained weights were obtained by pretraining the ResNet using single fractions (2D spatial data only) from the same training and validation set in an attempt to improve the spatio-temporal classification performance during actual training of the full ResNet-convRNN.

The TSViT, introduced by Tarasiou et al. (2023), was based on the original Vision Transformer (ViT) by Dosovitskiy et al. (2020). Vision Transformers differ in a number of operations compared to CNNs. ViTs process an image by creating fixed-size non-overlapping patches, which are then flattened into vectors. These vectors are passed through a linear projection layer to create patch embeddings. Positional encodings are added to preserve spatial information. Classification token is added to gather global relationship between tokens. The self-attention mechanism models relationships between all vectors, enabling the ViT to capture both local and global dependencies in the image. The output of the classification token is used for tasks like image recognition, leveraging the ViT's ability to analyze the entire image holistically. The TSViT was developed to be able to perform classifications on SITS, utilizing a ViT as backbone. TSViT extends the principle of the ViT by dividing a SITS sample into non-overlapping patches across both spatial and temporal dimensions. These patches are then tokenized and processed through a spatio-temporal encoder, which first analyzes temporal relationships before addressing spatial patch dependencies. This architecture has demonstrated state-of-the-art performance, surpassing previous methods (e.g. convRNNs) in several publicly available SITS semantic segmentation and classification datasets. This architecture was adjusted and implemented to perform the spatio-temporal classifications on the simulated $\gamma$- and DD-map ITS of the present study. Additional explanations of the included architectures are provided in Supplementary Material B.

A dual classification head was implemented for each architecture. This dual spatio-temporal classification head is visualized in Figure 3. It consisted of an average pooling layer reducing the feature maps dimensions, a flattening layer and two separate mini-encoders, reducing number of features into 256 and eventually six (spatial) or two (temporal) nodes for classification. This enables the model to predict both spatial and temporal classes simultaneously for each data sample and to learn both spatial and temporal information from the data set during one single training run. Cross-entropy loss was calculated for spatial and temporal predictions individually. Spatial and temporal loss values were summed and the summed values were used for model optimization.

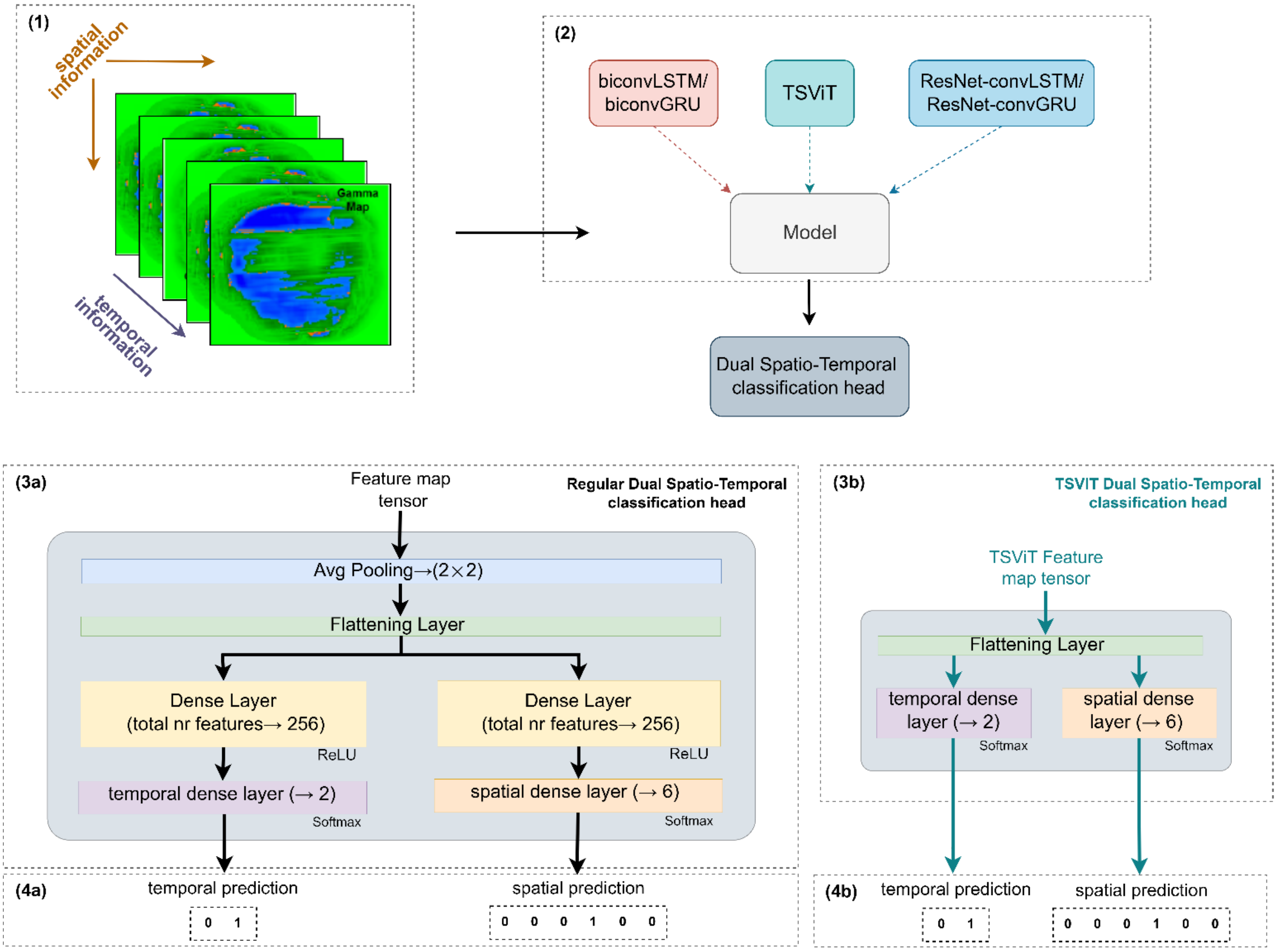

**Figure 3:** Schematic representation of the overall structure of the trained spatio-temporal architectures. (1) Pre-processed data was used as input for to the models (2), which were a variation of bi-directional convolutional Recurrent Neural Networks (BiconvRNNs), ResNet-convolutional Recurrent Neural Networks (ResNet-convRNNs) or Time Series Vision Transformer (TSViT) architecture. (3a) Output feature maps were classified by the dual spatio-temporal classification head. An adjusted version of the spatio-temporal classification head was created to fit the output feature maps of the TSViT (3b). Both classification modules serve as a mini-encoder, gradually reducing the number of features, after which two different predictions (one spatial, one temporal) are performed (4a) & (4b).

## 2.5 Evaluation

Accuracy and balanced accuracy (BA) were monitored during training and were used to evaluate model performance in the validation and test set. Accuracy and BA can be derived from a confusion matrix where the diagonal tiles from the top-left to the bottom-right indicate the correct classifications by the model, while all other tiles indicate incorrect classifications. The accuracy of a classification model is the ratio of correct classifications divided by all classifications performed by the model, as shown in equation (1):

$$\text{Accuracy} = \frac{\sum_{n=1}^{t} c_{nn}}{\sum_{n=1}^{t} \sum_{m=1}^{t} c_{nm}} \quad (1)$$

In equation (1), $c_{nn}$ corresponds to the correct classifications by the model, also called the true positives. The sum of all true classifications per individual class results in the total amount of true classifications predicted over all classes. The total amount of true classifications is then divided by the total amount of classifications done by the model - summed amount of $c_{nm}$ over all rows (n) and columns (m) in the confusion matrix - to obtain the accuracy value.

BA is defined as the sensitivity (or recall) for each individual class, averaged over the total number of classes. BA can also directly be calculated by using equation (2):

$$\text{BA} = \frac{\frac{c_{11}}{\sum_{n=1}^{t} c_{1n}} + \frac{c_{22}}{\sum_{n=1}^{t} c_{2n}} + \cdots + \frac{c_{tt}}{\sum_{n=1}^{t} c_{tn}}}{t} \quad (2)$$

Here, $c_{11}$, $c_{22}$ until $c_{tt}$ are the true positives of corresponding classes 1 to $t$. The total number of classes present in the dataset is $t$. BA is “balanced” due to each class having the same weight and importance, whereas normal accuracy is strongly influenced by class sizes. In the case of a balanced data set, accuracy and BA tend to converge to the same value (Grandini et al., 2020). BA is included in this work due to the imbalanced distribution of the temporal classes. Except tumor regression, all simulations contain 3×10 fractions, of which 20 belong to the systematic class and only 10 to the random class (Table 1). To a lesser extent imbalance is present for spatial classes as well, where only the number of tumor regression samples is underrepresented three to one compared to the number of all other spatial classes. Additionally, confusion matrices of the test set predictions were analyzed to gain insight into the performance of individual classes.

### 2.6 Computational Experiments

The architectures were developed and trained using PyTorch version 2.1.2 (Paszke et al., 2017). All training was performed on a 48 Gb RTX A6000 GPU (NVIDIA, Santa Clara, CA, USA). Hyperparameters were optimized using Bayesian optimization with the Optuna framework (Akiba et al., 2019). Details on this process and the results are included in Supplementary Material C. Hyperparameters were optimized for [3%,3mm] γ-maps and the same configuration was used for training the models on rDD maps. Additionally, an experiment was conducted to observe the effect of the number of fractions included in the input ITS on spatial and temporal performance. The number of fractions presented to the model at once was varied from three to nine fractions.

## 3. Results

### 3.1 Optimized model results

Classification performance of each architecture on the training, validation and test set is shown in Table 2. Overall, the training results of the models showed up to 0.96 in spatial and up to 0.95 in temporal accuracy. Training BA is in agreement with these results, also scoring up to 0.96 in spatial and 0.95 in temporal classification. Validation and test set results show a gradual decrease in performance in most models. Spatial validation results show a maximum of 0.89 for both accuracy and BA. Temporal validation accuracy and BA showed values up to 0.94 and 0.91, respectively. The highest test set spatial accuracy and BA were 0.80 and 0.81, whereas temporal classifications showed up to 0.93 and 0.90 in accuracy and BA, respectively.

The ResNet-convRNN shows the best spatial accuracy and BA of above 0.80 on the test set, hence, good performance. Temporal prediction performance of this model displays very good results with 0.93 in accuracy and 0.90 in BA. Figure 4 shows the confusion matrices corresponding to the spatial and temporal predictions of the ResNet-convRNN. The model performs excellent on tumor shift (0.98) and pleural effusion (0.97). Mediastinum shift and patient rotation show moderate to good test recall of more than 0.70. The model performs worst on tumor regression and patient translation (0.67). Tumor regressions were often falsely classified as tumor shift. Considering temporal classification of error nature, the model performs excellent on systematic errors (0.98) and good on random occurring errors (0.80).

While performing equally or slightly better on the temporal and spatial classifications in the train and validation set, the pretrained ResNet-convRNN shows lower spatial classification performance in accuracy (0.76), being 4 percent points lower and BA (0.76) being 5 percent points lower compared to the non-pretrained model. Temporal predictions were also lower compared to the non-pretrained model, with 0.91 and 0.87 accuracy, temporal predictions were outperformed with 2 and 3 percent points on accuracy and BA by the non-pretrained ResNet-convRNN, respectively.

Although displaying lower performance than the ResNet-convRNN, BiconvRNN results still demonstrate decent spatial accuracy and BA values of above 0.75. Temporal accuracy indicates good performance (>0.85). TSViT shows 0.68 for spatial accuracy and BA. TSViT temporal accuracy and BA was found to be 0.79 and 0.74, reporting the lowest spatial and temporal performance of all architectures. Yet, notable is that TSViT is the only model that scores consistent accuracy values across the training, validation, and test sets.

**Table 2:** An overview of the accuracy and balanced accuracy (BA) scores for every optimized and trained architecture in different set splits. BiconvRNN: Bidirectional-convolutional Recurrent Neural Network, ResNet-convRNN: ResNet-convolutional Recurrent Neural Network, TSViT: Time Series Vision Transformer.

| | | **Train** | | **Validation** | | **Test** | |
|---|---|---|---|---|---|---|---|
| | | **Spatial** | **Temporal** | **Spatial** | **Temporal** | **Spatial** | **Temporal** |
| BiconvRNN | accuracy | 0.92 | 0.91 | 0.86 | 0.89 | 0.76 | 0.87 |
| | BA | 0.92 | 0.89 | 0.87 | 0.86 | 0.77 | 0.85 |
| ResNet-convRNN | accuracy | 0.96 | **0.95** | 0.88 | 0.93 | **0.80** | **0.93** |
| | BA | 0.95 | **0.95** | 0.87 | 0.91 | **0.81** | **0.90** |
| ResNet-convRNN (ResNet pretrained) | accuracy | **0.96** | 0.95 | **0.89** | **0.94** | 0.76 | 0.91 |
| | BA | **0.96** | 0.94 | **0.89** | **0.91** | 0.76 | 0.87 |
| TSViT | accuracy | 0.67 | 0.81 | 0.67 | 0.82 | 0.68 | 0.79 |
| | BA | 0.67 | 0.75 | 0.66 | 0.76 | 0.68 | 0.74 |

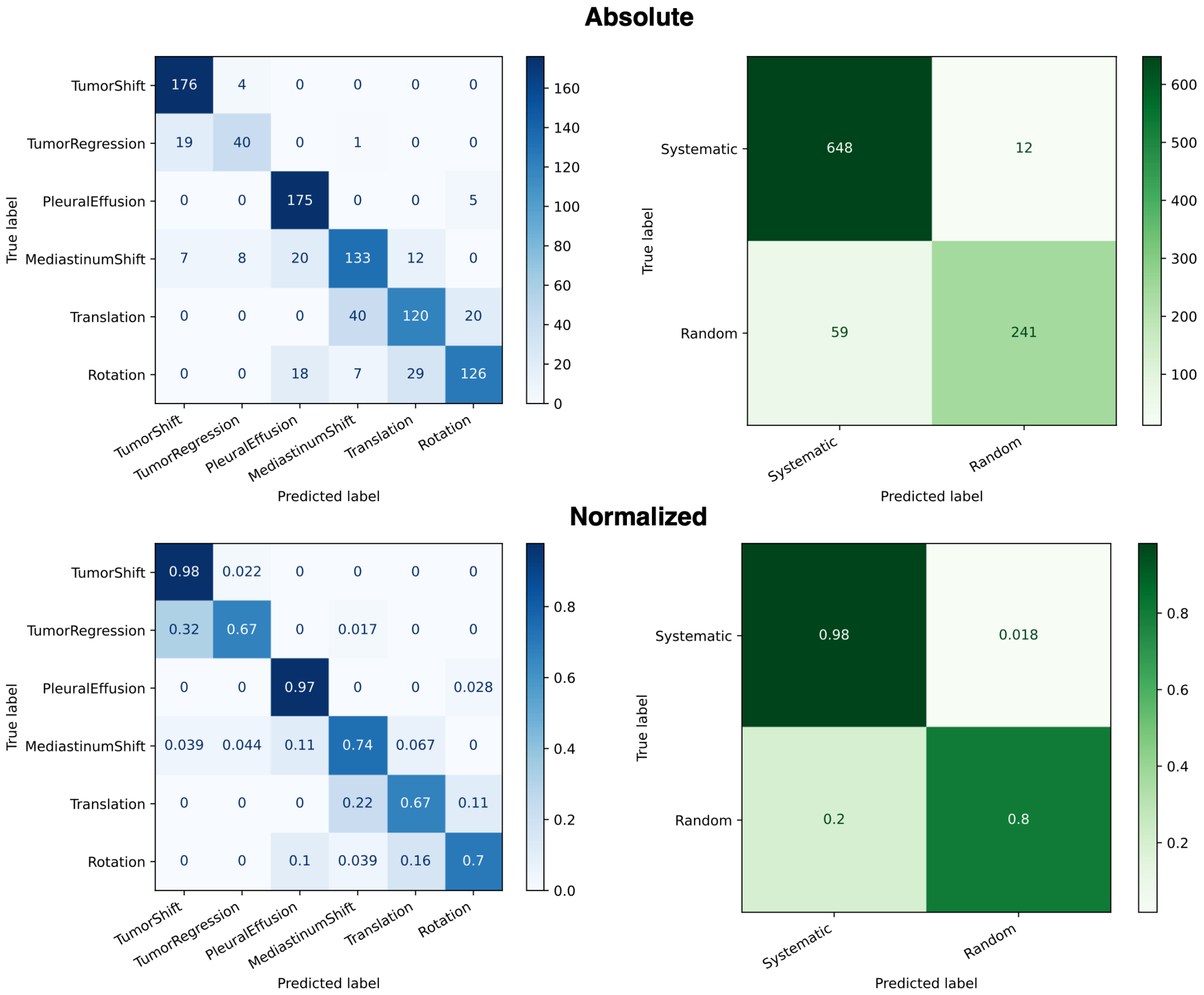

**Figure 4:** Absolute and normalized confusion matrices comparing predicted labels by ResNet-convRNN with the true labels on the test set. Blue colored confusion matrices correspond to spatial classification, green colored confusion matrices to temporal classification.

### 3.2 Input data comparison

Figure 5 visualizes a comparison between two distinct inputs ($\gamma$- and rDD-maps) for the best-performing model: ResNet-convRNN (non-pretrained). Notably, no considerable differences in spatial accuracy scores for different input data are found. The model trained on [3%, 3mm] $\gamma$-maps results in a spatial accuracy of 0.802, while the rDD-trained model produces a slightly lower value of 0.798, reflecting a negligible differ-ence of 0.4 percent point. Similarly, spatial BA shows a minimal difference of only 0.7 percent point between γ-maps (0.803) and rDD-maps (0.810). Temporal performance showed bigger differences in temporal accuracy with a 5.1 percent point higher value in γ-maps (0.926) compared to rDD-maps (0.875). Temporal BA was slightly (0.5 percent point) higher using γ-maps (0.892) compared to rDD-maps (0.887).

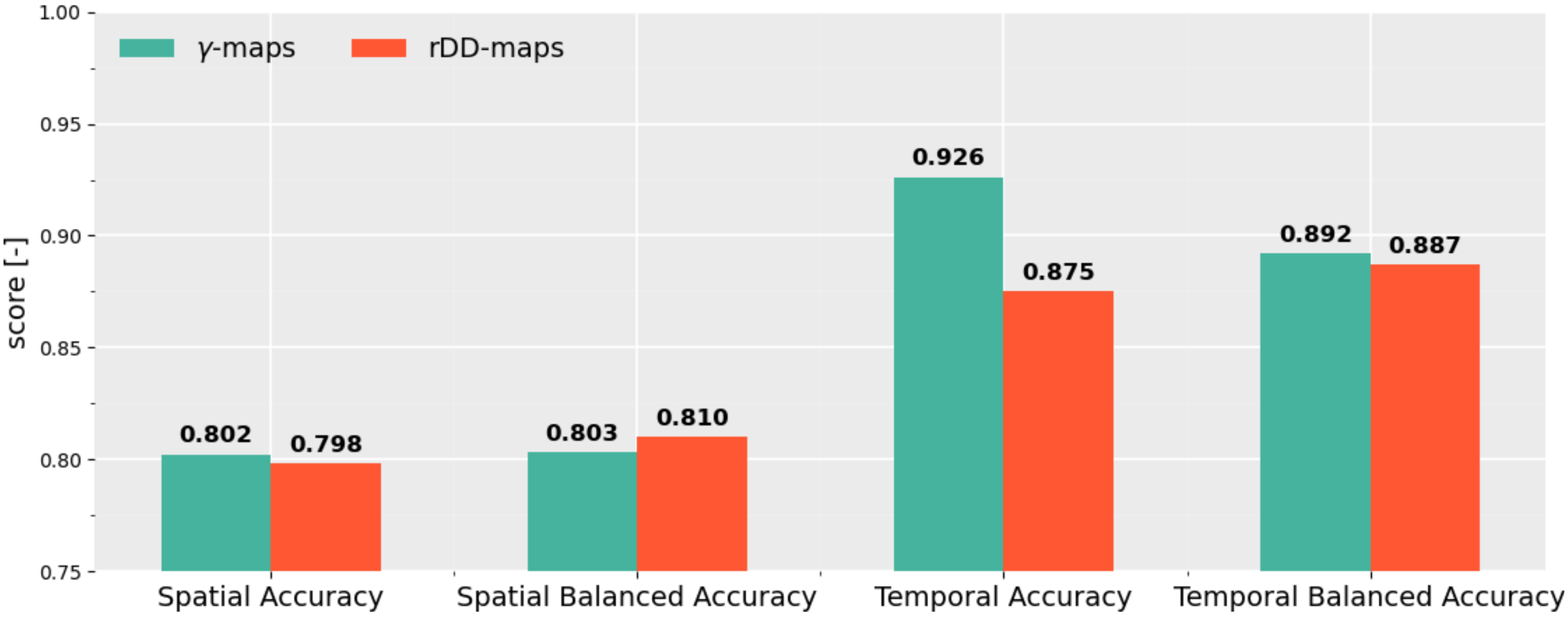

**Figure 5:** Performance overview of two different image comparison methods used as input for a ResNet-convRNN architecture, trained using an image time series of 5 fractions. The performance of the models trained on [3%,3mm] γ-maps and relative dose difference (rDD)-maps, are indicated by green and orange, respectively.

### 3.3 Influence of number of fractions

To assess the impact of the number of fractions in the input ITS, the non-pretrained ResNet-convRNN architecture was retrained, varying the number of fractions ranging from 3 to 9. Figure 6 illustrates accuracy and BA scores for the comparison of the different numbers of fractions. In all sets a noticeable trend appears, revealing an overall increase in temporal performance. Especially in the test set temporal accuracy progresses from 0.860 (using 3 fractions) up to 0.943 (using 8 fractions). A similar increase in temporal performance can be seen using BA. In contrast, varying the number of fractions in the model input does not seem to affect spatial performance.

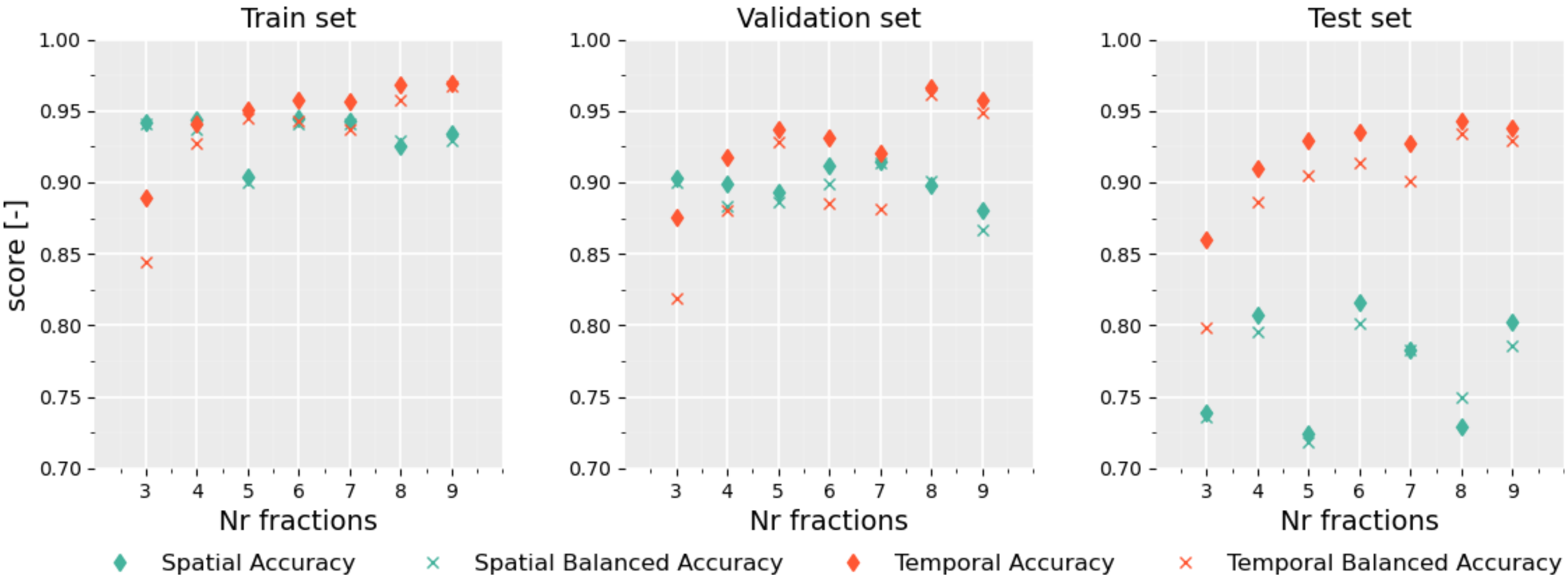

**Figure 6:** Visual representation of the influence of the number of fraction used as input. Accuracy - indicated by the diamonds - and balanced accuracy (BA) - indicated by the crosses - values are plotted against the number of fractions used during training of the ResNet-convRNN architecture. The spatial scores correspond to green and temporal scores correspond to orange.

## 4. Discussion

The results in Table 2 show all models are well able to classify both the error type (spatial) and the error nature (temporal) in multi-fraction EPID dosimetry data. The ResNet-convRNN showed the best performance on the test set, outperforming the pretrained ResNet-convRNN, BiconvRNN, and TSViT on both spatial and temporal classifications.

In the comparison between the models, the difference in the number of trainable parameters per model is notable. Supplementary Material C, table C3 shows that the number of BiconvRNN parameters (∼325k) is considerably lower compared to the number of parameters in the ResNet-convRNN (∼7.5M). While models of such sizes often struggle with overfitting to the training data, this may indicate that the BiconvRNN still un-derfits to the spatio-temporal classification task relative to the ResNet-convRNN architecture. Furthermore, the architectural structure can greatly influence classification performance. However, to properly test this reasoning, a comparison has to be made encompassing approximately equal number of parameters in each architecture. This can be done by removing modules from both the ResNet and convRNN, i.e. reducing the number of layers, without changing the proportion of spatial and temporal-specific parameters in the architecture.

Pretraining was shown to improve training performance based on the train and validation results shown in Table 2 (except for temporal accuracy which is slightly higher in the non-pretrained ResNet-convRNN). On the test set, however, ResNet-convRNN displays better classification performance, which may indicate overfitting of the pretrained ResNet-convRNN to the training and validation sets. The finetuning of a pretrained model on a new problem (transfer learning) has been extensively described in literature (Zhuang et al., 2020). In the present work the same dataset is used for pretraining and finetuning, yet, the pretraining is only done on individual 2D fractions ($\gamma$- or rDD-maps) classifying spatial information only. By pretraining on the same dataset, the pretrained ResNet-convRNN model was likely configured too specific to the training samples, leading to overfitting of the model. In future research, the impact of pretraining a model using datasets that are either completely different, come from the same domain or are the same dataset, could be a valuable avenue to better understand pretraining on spatio-temporal model performance.

Tarasiou et al. (2023) showed substantial performances of accuracies up to 0.947 with their proposed TSViT trained on remote imaging ITS datasets. In the present results, TSViT showed lowest performance in spatial and temporal classifications. While model performance depends on several factors such as the model architecture, the classification task at hand, and the type of input images, the dataset size is also probably of big influence on model performance. Expanding the dataset will most likely improve generalization capability. This is especially the case training transformer models which lack the hard inductive biases that are present in CNNs. Hard inductive biases improve model performances in smaller datasets, but limit model performance in relatively larger datasets (d’Ascoli et al., 2021). This may cause the underperforming values of the TSViT model since a relatively smaller data set is used in this work compared to the datasets used in Dosovitskiy et al. (2020).

The proposed spatio-temporal classification head was very well able to simultaneously predict the spatial and temporal classes in the dataset. During training, models showed the expected training behavior by simultaneously decreasing spatial and temporal loss as training progressed. The main advantage of this approach is that the models did not need to be trained on spatial and temporal classification tasks individually, saving substantially on training time and computational resources. Spatio-temporal classification performance could be further optimized by setting weights for the spatial and temporal loss values. This could be of added value when the training loss of only one task is improving (e.g. only temporal loss). In such a situation more focus can be set to the other task by increasing the proportional weight. In addition, a comparison of the dual spatio-temporal classification head performance with individually trained models can be investigated. By training architectures on the spatial and temporal task individually, performances can be compared with the performance of the dual spatio-temporal classification head, to examine whether individual training shows improved results since the individually trained models are being optimized on a single task, instead of being optimized at two tasks at once.

Besides the standard [3%, 3mm] $\gamma$-maps, ResNet-convRNNs were trained on simpler to calculate, yet providing more spatial image information, rDD-maps. Results can partly be compared with the results found in the work of Wolfs and Verhaegen (2022). In the study of Wolfs and Verhaegen, (2022), rDD-maps showed up to 5 percent point improvement compared to the standard [3%, 3mm] $\gamma$-maps in the identification of mechanical error types. Results in the present work show no apparent performance improvement in spatial classifications, Except for temporal accuracy, which shows a 5.1 percent point higher value using $\gamma$-maps. Temporal BA, conversely, also showed no apparent difference in performance. Differences in results compared to previous work may be caused due to the differences in error types included between these works. While the improvement of performance as shown by Wolfs and Verhaegen (2022) concerns mechanical errors, detectable with pre-treatment EPID dosimetry, this type of error is not present in the dataset used in the presented work. Mechanical errors may exhibit much smaller spatial details in dose comparison images compared to anatomical and positioning errors, and their detection is therefore more likely to be improved using more sensitive dose comparison methods as input for the AI model. As only anatomical and positioning errors, detectable with transit EPID dosimetry, are included in this work it was not possible to evaluate this directly.

The number of fractions used as input to each model was varied in the computational experiments. Figure 6 shows that temporal classification scores improved in the train, validation, and test set as the number of fractions in each input sample increased. The use of up to five fractions showed the most improvement in temporal performance in the test set (accuracy and BA $\approx$ 93%) and continued to improve but less substantially until the use of eight fractions. The improvement in temporal accuracy as the number of included fractions increases is expected since the model is presented more temporal information per input sample. However, by increasing the number of fractions, the total number of available input samples for training decreases. Due to a decreasing number of training samples, the chance of overfitting to the training data may become more apparent and model generalizability will reduce. This may lead to a decrease in spatial performance as the number of samples decreased. The results in Figure 6 showed spatial performance did not suffer from this decrease using fewer numbers of training samples. Model performance is measured using the accuracy and BA score. The advantage of using BA was shown in the confusion matrices in Figure 4 and Table 2. BA starts to deviate from the regular accuracy score when misclassifications occur in classes containing more or less samples compared to other classes. For ResNet-convRNN, the spatial scores show 0.80 for accuracy and 0.81 for BA. Though only deviating 1 percent point, the confusion matrices showed that the ResNet-convRNN performs worst on tumor regression, containing 60 samples in the test set. Relative to other classes, tumor regression is underrepresented. This is due to the only systematic, and not random, temporal property of tumor regression in the dataset. Other classes, such as tumor shift, contain three times more samples than tumor regression. This imbalance could draw misleading conclusions about a model’s performance when only reporting accuracy. BA takes this imbalance into account (Mosley, 2013).

A limitation of this work is the hyperparameter optimization. Although an extensive Bayesian parameter search with 80 trials (i.e. hyperparameter configurations) was used, there may always be potential performance gains extending this process. Furthermore, the use of k-fold cross validation could have given a more robust overview of the model performance in the train and validation set. By training and validating the model over k different splits of training and validation sets, a mean score can be reported including uncertainty metrics. Using this, potential problems like selection bias can be flagged and prevented (Cawley and Talbot, 2010).

The importance of error classification and the ability to determine random or systematic error occurrence when monitoring multiple fractions, has been shown to be of great value in improving RT treatment (Herman, 2005; Persoon et al., 2012). However, various approaches in this work can be considered to further improve the results of the proposed models. One possible limitation is the assumption of only a single error type within a single fraction. Although it is rare, multiple errors of notable magnitude can be simultaneously present during a single dose delivery. Van den Berg et al. (2024) investigated the ability of CNNs to identify simultaneously occurring errors in individual fractions and showed this approach was feasible. This can be further investigated in future studies considering multiple fractions.

Additionally, the present multi-fraction work only included 2D-TI images as classification model input. The study of Schyns et al. (2016) showed that under certain conditions, errors may not be visible in 2D-TI PDIs, as discrepancies from different angles can cancel each other out when adding up the dose images taken at different angles. The use of 2D time-resolved (TR) data can prevent this effect and has also been successfully used to train advanced AI models for error identification (Iarkin et al., 2024).

Last, it should be noted that the results in this work are based on simulated data, which do not contain the measurement uncertainties present in measured EPID data. The use of clinically measured EPID dosimetry data for training AI models, however, remains challenging since the creation of such a dataset is very labor intensive and requires highly accurate annotations. In the most optimal case, deep learning models could be directly trained on measured EPID dosimetry data or pretrained on simulated data, with subsequent finetuning on clinically measured EPID dosimetry data to assess model generalizability.

## 5. Conclusion

This work has presented the capability of DL models to simultaneously identify both the type of error as well as the nature of the error occurring over time in dose comparison images using multiple simulated fractions. This shows the potential of automated DL-based identification and monitoring of clinically occurring errors using EPID dosimetry-based DGRT. Further research is necessary to further improve classification performance, using more extensive hyperparameter optimization, including 3D-TI or 2D-TR data, and expanding the dataset by including more patients and training or testing on highly accurate annotated measured data.

# Supplementary Material

## Supplementary Material A: Data pre-processing and augmentation steps

As a result of the simulations, the 2 dimensional Time Integrated (2D-TI) dose distribution images were acquired. These images were pre-processed using MATLAB version R2019b (MathWorks, Natick, MA, USA). First, a 10% low dose threshold was applied. Thresholded $\gamma$-maps were then created using [3%, 3mm] dose difference and distance-to-agreement criteria. Additionally, relative dose difference maps (rDDs) were created from these thresholded 2D-TI dose images. rDDs were created by first subtracting the $\text{PDI}_0$ from the $\text{PDI}_n$ and scaling the pixel values by the maximum value of $\text{PDI}_0$.

Several augmentation operations were performed on-the-fly during AI model training. Before inputting the images into the network, three different augmentation techniques have been included to increase the robustness of the model. Random horizontal and vertical flipping and random rotation were introduced. Random flipping was introduced with a probability of 50%. Random rotation from -30 to 30 degrees was introduced randomly selecting the degree of rotation within these bounds. Rotations were performed in both clockwise and counter-clockwise directions.

**Table A1:** Below an overview of all preprocessing steps is shown. Raw input data (images and labels) were processed on the fly to fit the information into a format that implemented deep learning models suit.

| Preprocessing | Operation |
| --- | --- |
| Resize | 1) Remove all rows and columns containing NaN values<br>2) Row /column removed image → (128x128) |
| Normalize | 1) Clipping: min: -3; max: 3<br>2) $x_{\text{norm}} = \frac{x - x_{\text{min}}}{x_{\text{max}} - x_{\text{min}}}$ |
| **Augmentation** | **Operation** |
| Random horizontal flip | Flips images horizontally with a probability of 50% per batch |
| Random vertical flip | Flips images vertically with a probability of 50% per batch |
| Random rotation | Randomly applies rotations of up to 30 degrees to images in both clockwise and counter-clockwise orientations. |

## Supplementary Material B: Spatio-Temporal architectures

Deep learning architectures handling spatio-temporal data were developed and implemented for 2D $\gamma$- and rDD-map classifications. In literature, common ITS handling (spatio-temporal) architectures are either a combination or specific variant of RNNs [1, 2, 3]. These have been shown to perform well in spatio-temporal classifications, primarily in remote satellite imaging [4, 1] and to some extent in the medical imaging field [5]. Three different architectures (four different configurations) were included in the present study to predict spatial (error type) and temporal (error nature) classes.

### ConvRNN

Introduced by Shi et al. (2015), (unidirectional) convLSTMs are an adjusted form of the regular Long Short Term Memory LSTM architecture [6]. Regular LSTMs were introduced to solve the exploding or vanishing gradients in RNNs when processing long sequences [7]. The main adjustment in the convLSTM cells compared to original LSTM cells is that internal matrix multiplications are exchanged with convolution operations. As a result, data flowing through the convLSTM cells maintain their spatial input dimension compared to flattened feature vectors in conventional LSTMs. A closely related approach to the convLSTM is the convolutional Gated Recurrent Unit (convGRU) in which matrix multiplications were also exchanged by convolutions [8]. ConvLSTM and convGRU architectures have similar goals and architectures, though there are some key differences between them which is shown in detail in figure B1b. In short, convLSTMs and convGRU differ the same way from each other as LSTMs differ from GRUs, namely: convLSTM cells contain three gates (the input gate $i_t$, forget gate $f_t$, and output gate $O_t$), to control information flow within the cell (the left-hand cell in figure B1b). These gates determine what information to retain, discard, or output. In contrast, convGRU cells contain two gates: the reset gate $r_t$ and update gate $z_t$ (visualized on the right-hand in figure B1b). The reset gate decides how much of past information to forget, while the update gate determines the relevance of new information. Another difference lies in their memory cells. ConvLSTMs maintain a separate cell state and hidden state ($C_t$ and $h_t$, respectively), where the former preserves long-term memory across time steps and the latter contains output information. In contrast, convGRUs combine the cell state and hidden state into a single array $h_t$, simplifying the architecture. An example of one (uni-directional) convRNN architecture is indicated by the orange ‘Forward method’ in figure B1a. Both architectures served as backbone modules in the developed models for 2D TI-image classification.

## BiconvRNN

BiconvRNNs (BiconvLSTM and BiconvGRU) are an enhanced variant to the unidirectional convRNN [9, 10]. Here, two sets of cell gates are maintained for each convRNN cell: one for a forward sequence and another for a backward sequence in time. BiconvRNNs extract feature information in both directions of the time sequences from the input and potentially gain a better understanding of the entire temporal dimension. As shown in figure B1a, the model consists of two identical pipelines containing identical cells (either all ConvLSTM or convGRU cells, shown in figure B1b). The difference between the two unidirectional convRNN’s (or pipelines) is that in one the sequential data is sent in the original temporal order (original chronological order) through the convRNN. In the second cell, data is sent in the opposite direction compared to the first convRNN (or reversed chronological order). Both outputs are then stacked and passed through a convolutional layer to get a final hidden representation for that time step. This hidden representation is then passed to the next layer in the BiConvRNN module as input.

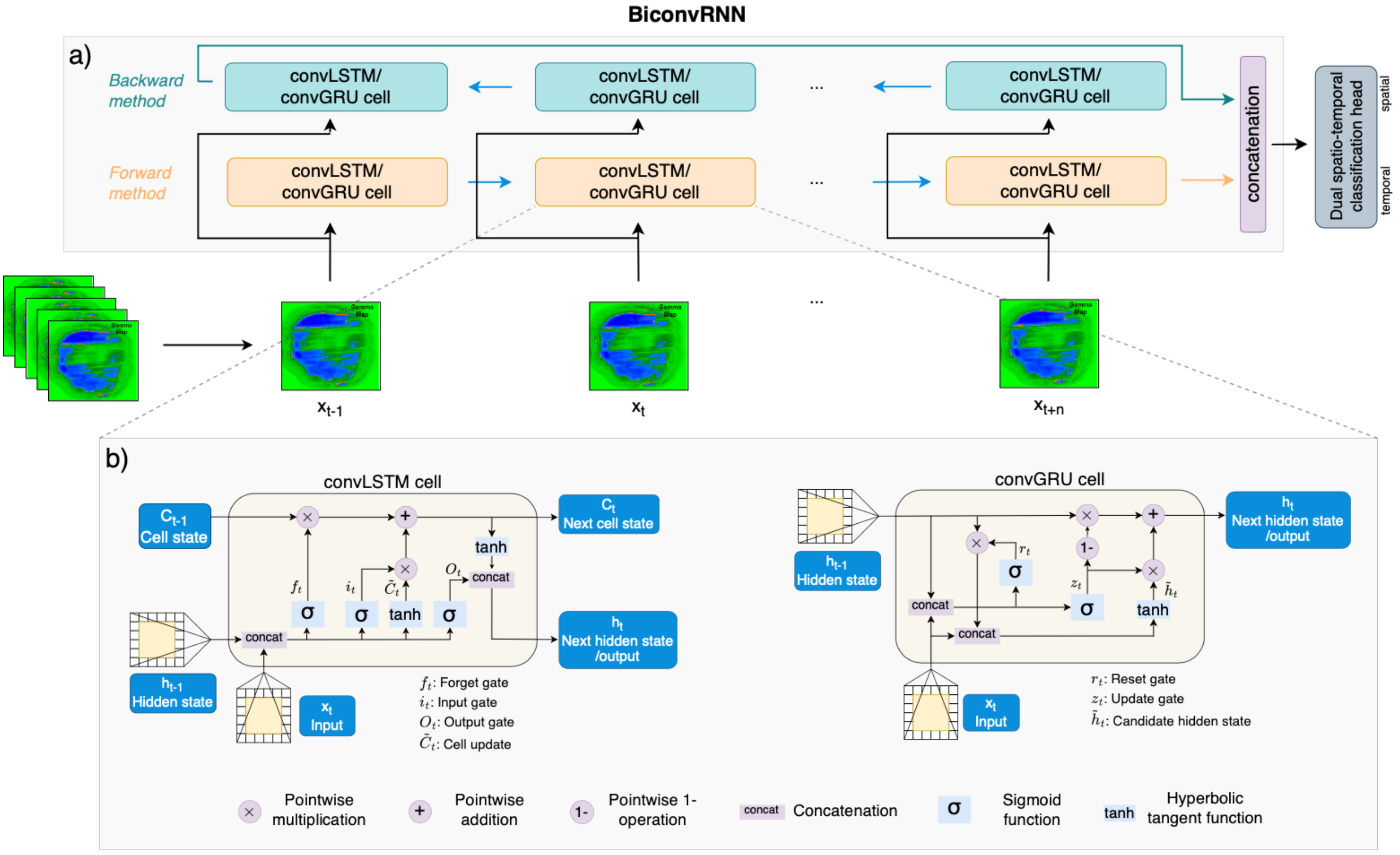

**Figure B1:** A visual representation of implemented BiconvRNN. (a) The input is sent through the model in opposite directions: a forward and backward method (forward method is the conventional unidirectional convRNN). Outputs were concatenated and sent to the dual spatio-temporal classification head. (b) The BiconvRNNs made either use of convLSTM or convGRU cells to learn spatio-temporal information from the input. In convLSTM cells, $i_t$ is the input gate, $f_t$ the forget gate, and $O_t$ is the output gate. These gates control the flow of information through the cell. The reset gate: $r_t$ and the update gate: $z_t$ serves this same purpose in convGRU cells. [6, 11, 12]

## ResNet-convRNN

In several studies working with spatio-temporal data, combinations of CNN and convRNN architectures were proposed [13, 14, 15, 16]. These combined (or hybrid) architectures outperformed stand-alone convRNN or CNN models using spatio-temporal data. Based on these architectures, a Resnet-convRNN hybrid architecture was developed as shown in figure B2 and trained in this work. This architecture uses a ResNet-9 (with the classification layer removed) as backbone after which the feature maps are sent to the convRNN. Since ResNet architectures conventionally were developed for single image classification, it is possible to pre-train the ResNet backbone and load in the pretrained weights of the ResNet before training the ResNet-convRNN architecture on multiple fractions. Pre-training of the ResNet was done on the same dataset, only taking into account single fraction images for spatial classification. Using pre-training of the ResNet, the ResNet-convRNN is expected to be assisted by pre-trained parameter weights and improve spatial performance while training spatio-temporal classifications. The pre-training data set was split in the exact same train, validation and hold-out test sets as used in the ITS (for spatio-temporal training of the ResNet-convRNN), this is done to ensure no biased predictions could influence model performance also in multiple fraction training. Lastly, ResNet9 layers were either frozen or left active to include an potential improvement to the ResNet-convRNN training performance.

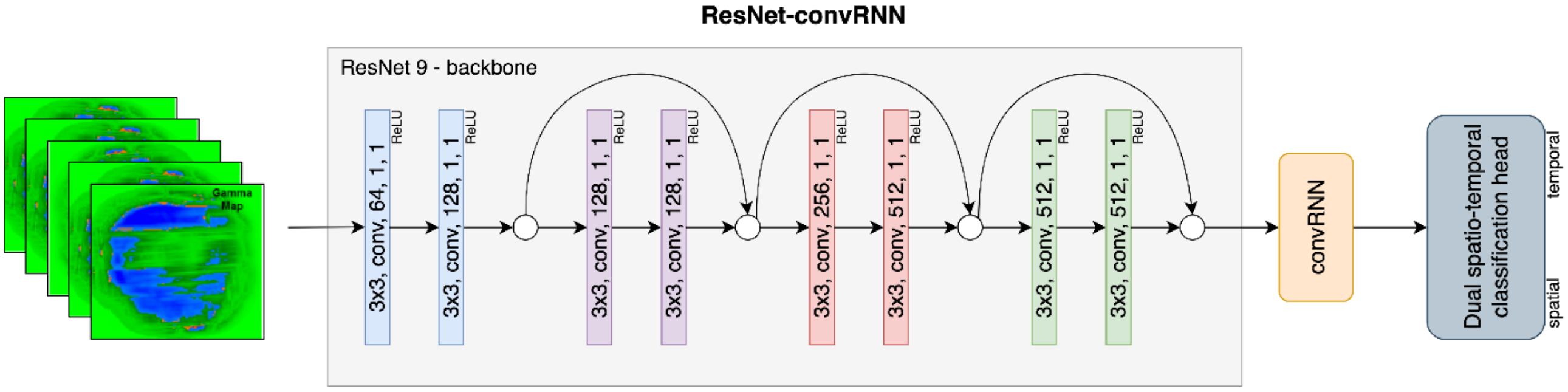

**Figure B2:** A schematic overview of the developed ResNet-convRNN structure is shown above. Input (from the left) is sent through ResNet-section of the model, considering spatial information. Secondly, (ResNet-) feature maps are sent through the convRNN section to extract mainly the temporal representation of the input. The convRNN section is identical to the forward pass shown in figure B1. After the convRNN section, average pooling is applied to the feature maps to support spatio-temporal classification.

## TSViT

After the introduction of the vision transformer (ViT), self-attention showed its potential for application to image time series classifications [17]. This led to the introduction of the Time Series Vision Transformer (TSViT) by Tarasiou et al (2023) [3]. This model, based on ViT, was built to perform classifications on satellite ITS (SITS), outperforming convRNN models at the same task. In figure B3, a visual representation of the for this study adjusted original TSViT architecture is shown. The TSViT can generally be divided in the following modules: a patch embedding layer, token embedding, temporal encoder, spatial encoder and classification head. In the patch embedding layer, patches were created similarly to regular ViT patch embedding. The difference is that this patch embedding is independently performed on the number of fractions present in the input, creating patches in different spatial and temporal location. The tokenization layer, created temporal tokens (defining the position of each fraction in the time series) and spatial tokens (defining the position of each patch within every individual fraction image). The temporal tokens subsequently are sent to the temporal encoder where temporal feature maps were created. Temporal feature maps were concatenated with their corresponding spatial position in each image and inputted to the spatial encoder, creating spatial feature maps. Minor adjustments were made to the original TSViT architecture. Temporal position encoding was adjusted to the maximum number of fractions possible in this dataset (10).

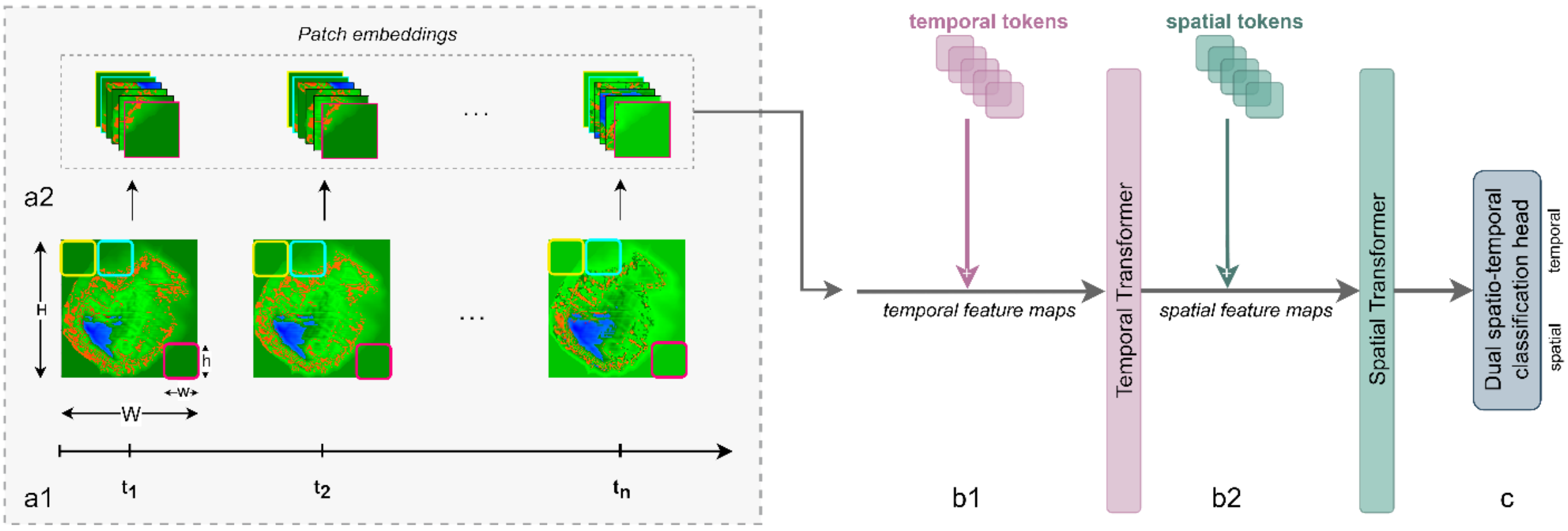

**Figure B3:** A visualization of the workflow used in the TSViT. First, the spatio-temporal information of the input is divided per fraction is displayed in (a1). Here, t1, t2, etc. correspond to the individual fractions present in the ITS. These individual fractions were divided in patch embeddings (a2) and concatenated with temporal tokens, before being sent to the temporal transformer (b1). Temporal transformer outputs were then concatenated with spatial tokens prior to the spatial transformer layer (b2), after which the spatial and temporal classifications were performed by the spatio-temporal classification head (STCH) (c).

# Supplementary Material C: ResNet pretraining and Hyperparameter optimization

## ResNet pretraining

**Table C1:** The used hyperparameters of the pretrained ResNet-9 backbone architecture.

| Hyperparameter | Value |
| --- | --- |
| Architecture | ResNet9 |
| Batch size | 20 |
| Epochs | 100 |
| Learning rate | $1e^{-4}$ |
| Dropout | 0.3 |
| Weight decay | 0.01 |
| Nr fractions | 1 |
| Optimizer | Adam |

## Hyperparameter search grid

**Table C2:** The hyperparameter grid used to find the fine-tuned values. Hyperparameters include: number of fractions, Dropout, RNN-backbone, freeze ResNet layers, patch size, number of multi-layer-perceptron heads (nr mlp heads), embedded dropout (emb dropout), optimizer type, learning rate and weight decay.

| Hyperparameters | Value | | |
| --- | --- | --- | --- |
| | **ResNet-convRNN** | **BiconvRNN** | **TSViT** |
| nr fractions | [3 - 9] | [3 - 9] | [3 - 9] |
| Dropout | [0.2 - 0.4] | [0.2 - 0.4] | [0.2 - 0.4] |
| RNN backbone | [convLSTM, convGRU] | [convLSTM, convGRU] | n.a. |
| nr convRNN layers | [2 - 10] | [2 - 10] | n.a. |
| freeze ResNet layers | [True, False] | n.a. | n.a. |
| patch size | n.a. | n.a. | 4 - 32 |
| nr mlp heads | n.a. | n.a. | 2 - 8 |
| emb dropout | n.a. | n.a. | - |
| optimizer | [Adam, Adagrad, SGD] | [Adam, Adagrad, SGD] | [Adam, Adagrad, SGD] |
| learning rate | [$1e^{-6}$ - $1e^{-2}$] | [$1e^{-6}$ - $1e^{-2}$] | [$1e^{-6}$ - $1e^{-2}$] |
| weight decay | 0.005 | 0.005 | 0.005 |

### Fine tuned hyperparameters

**Table C3:** An overview of the fine-tuned hyperparameters used for spatio-temporal classifications.

| **Hyperparameters** | **Hyperparameter values** | | |
| --- | --- | --- | --- |
| | **ResNet-convRNN** | **BiconvRNN** | **TSViT** |
| nr fractions | 5 | 3 | 8 |
| dropout | 0.30 | 0.25 | 0.15 |
| RNN backbone | convLSTM | convLSTM | n.a. |
| nr convRNN layers | 3 | 4 | n.a. |
| freeze ResNet layers | False | n.a. | n.a. |
| patch size | n.a. | n.a. | 8 |
| nr mlp heads | n.a. | n.a. | 3 |
| emb dropout | n.a. | n.a. | 0.1 |
| optimizer | Adam | Adam | SGD |
| learning rate | $5.542\ e^{-5}$ | $3.312\ e^{-3}$ | $4.539\ e^{-3}$ |
| weight decay | 0.005 | 0.005 | 0.004 |
| Nr parameters | 7,472,584 | 324,864 | 1,464,592 |

## References for the Supplementary Material